\documentclass[twocolumn,showpacs,preprintnumbers,amsmath,amssymb]{revtex4}

\usepackage{graphicx}
\usepackage{dcolumn}
\usepackage{bm}

\begin{document}
\newcommand{\goo}{\,\raisebox{-.5ex}{$\stackrel{>}{\scriptstyle\sim}$}\,}
\newcommand{\loo}{\,\raisebox{-.5ex}{$\stackrel{<}{\scriptstyle\sim}$}\,}

\title{Azimuthal asymmetries of nuclei produced in nucleus-nucleus collisions 
at intermediate energies.}

\author{ R. Ogul$^1$, N. Buyukcizmeci$^1$, A. Botvina$^{2,3}$, T. Reichert$^{4}$, 
 M. Bleicher$^{2,3}$} 
\address{$^1$Department of Physics, Selcuk University, TR-42079 Konya, T\"urkiye}
\address{$^2$Institute for Theoretical Physics, J. W. Goethe University, 
D-60438 Frankfurt am Main, Germany.} 
\address{$^3$Helmholtz Research Academy Hesse for FAIR (HFHF), GSI Helmholtz 
Center, Campus Frankfurt, Max-von-Laue-Str. 12, D-60438 Frankfurt am Main, Germany} 
\address{$^4$Theoretical Physics Department, CERN, 1211, Geneva 23, Switzerland} 


\date{\today}

\begin{abstract}

The production of nuclei in nucleus-nucleus reactions at intermediate 
energies may lead to essential asymmetries in their momentum 
distributions. As an instructive example we consider mid-central 
collisions of $^{108}$Sn + $^{112}$Sn at 270 MeV/nucleon. We suggest 
that the nuclei are formed at subnuclear density from the dynamically 
produced baryons in the phase coexistence region of the nuclear 
liquid-gas phase transition during the expansion of nuclear matter. 
Our theoretical approach consists of the Ultra-relativistic Quantum 
Molecular Dynamics (UrQMD) model which describes  the production of new 
baryons, and the evolution of nuclear matter toward low density. 
Then the Statistical Multifragmentation Model (SMM) describes the 
nucleation, i.e. the formation of final nuclei, based on the local 
equilibrium concept. We explain how the spatial and momentum 
asymmetry of the produced nuclei is generated in these reactions, and 
emphasize the special role of the spectator residues. Finally, we 
compare our calculations to recent experimental data. 

\end{abstract}



\maketitle

\section{Introduction}

It is known that heavy-ion collisions at energies around the Fermi 
energy ($\sim$50 MeV per nucleon) and at high energies open 
a new effective way 
for producing nuclear elements (see, e.g., one of the first observation 
Ref.~\cite{Gos77}). It is expected that the excited nuclear matter 
produced in such collisions will expand to the subnuclear densities. 
In this case the many-body interaction between baryons can lead to 
the formation of new clusters (including exotic ones) which are not 
possible to obtain in other nuclear reactions 
\cite{FOPI10,Aic20,Bot21,Bot22,Buy25}. This process may be also 
considered 
as a complementary way for producing elements in Universe. 
On the other hand nucleus-nucleus collisions will lead to a 
special arrangement of the produced nuclei which can be used 
to extract of important physical information of the source. In 
particular, the azimuthal distribution and correlations of nuclei 
are interesting and they are already used for the determination 
of the nucleon-nucleon interaction in dense matter 
\cite{Rei97,Zhe99,Rei12,LeF16,Bot17a,Tar24,Gao23,Abo23,Tom25}. 
In this paper we 
investigate one of the reasons for these correlations and how they 
may help to identify the production mechanisms of the nuclei, including 
the time intervals and sources related to the formation of nuclei.

Previously the production of light nuclei in central collisions of 
$^{132}$Sn + $^{124}$Sn and $^{108}$Sn + $^{112}$Sn at 270 
MeV/nucleon has been studied in the framework of the statistical 
model with the 
hypothesis of local chemical equilibrium \cite{Ogu26}. The model 
suggested that the nuclei are formed  from the dynamically produced 
baryons during the expansion of the matter which can be sub-divided 
into the local highly-excited nuclear clusters. The nucleation takes 
place inside these clusters, when the clusters enter the phase 
coexistence region of the nuclear liquid-gas phase transition at 
subnuclear density. This process is described within the microcanonical 
version of  the statistical multifragmentation model (SMM) as a decay 
of hot clusters into final nuclei. The comparison with experimental 
data was convincing and supports the proposed reaction 
mechanism. However, the central source for nuclei does not suggest 
any asymmetry in the nucleation mechanism. Therefore, in the present 
study we turn to mid-central heavy-ion collisions.

An essential feature of mid-central nuclear collisions is that beside 
abundant production of new particles one also obtains weakly interacting 
and non-interacting spectator nucleons which form the residual nuclei. 
These residues move approximately with the velocities of the target and 
projectile and thus form the reaction plane which removes the isotropy 
expected in central collisions. 
The secondary interactions of newly produced particles with the residues 
can lead to new effects and may cause an asymmetry in the momentum 
distributions of the final products: It can influence the momenta of both 
produced nucleons and light nuclei. We expect these effects to be especially 
important for collision energies starting from the Fermi energy up 
to about 1 GeV per nucleon. Because in this case the passing time of the 
target and projectile through each other ($\sim$ 10~fm/c) is 
comparable with the time needed to produce new particles in individual 
hadron collisions. For this reason their secondary interaction probability 
with spectator nucleons is enhanced. The importance of the 
residual nuclei production at these energies were demonstrated in 
many experiments \cite{Xi97,Ogu11,EOS,Dag99}. The beam energy 
selected for our study (270 MeV/nucleon) is quite typical for 
investigating the anisotropical behaviour of the reaction products in 
this energy range.

\section{Distributions of nucleons after the dynamical stage}

To describe the initial dynamical reaction stage which consists of the 
baryon production and their expansion we apply the Ultra-relativistic 
Quantum Molecular Dynamics (UrQMD)  model \cite{Ble99,urqmd1}. 
This model involves individual binary hadron-hadron collisions 
including the influence of the surrounding matter, the secondary 
interactions, and the decay of hadron resonances. This transport 
model has been successful in the description of a large body of data 
obtained both at high and intermediate energies (see, e.g., 
Refs.~\cite{Tom22,Tom23} and references in). At the given beam 
energy (270 MeV per nucleon) the dynamical evolution is calculated 
until 40 fm/c, i.e. until the rate of the hadron interactions decreased 
considerably, then we start to consider the nucleation process. 
The advantage of the Monte-Carlo transport description is that 
it provides event-by-event calculations of the baryon production. This 
is important for investigating particle correlations, which are crucial 
for the clusterization phenomena. Because of the density fluctuations 
in the expanding nuclear matter the created baryonic matter can be 
subdivided into 
the excited nuclear clusters, which we describe with the Clusterization 
of Baryons (CB) model \cite{Bot21,Bot15}. In the next reaction stage, 
we assume that these excited clusters are in local chemical equilibrium. 
In order to describe the final nucleation process taking place inside the 
clusters we use the Statistical Multifragmentation Model (SMM)  
\cite{Bot87,SMM,Bot06,Bot07},  which has been shown in the past 
to provide a very good description of the experimental data obtained 
in heavy-ion collisions 
\cite{Xi97,Ogu11,EOS,SMM,Bot95,MSU,INDRA,TAMU,Vio01,Pie02}.

The starting point is the phase space distributions of nucleons after 
UrQMD: We consider two set-ups of the UrQMD model. First is the cascade 
version,  without any nucleon-nucleon potential interaction. In the 
following it is denoted as CAS. Another set-up uses the Chiral Mean 
Field potential interaction of nucleons, and it is denoted as CMF 
\cite{Ste25}. 
The difference between these two set-ups may be important for 
understanding the reason of the nucleon asymmetries. With these 
versions we calculate $^{108}$Sn + $^{112}$Sn collisions at an 
intermediate energy of 270 MeV per nucleon.  We consider central 
collisions, with impact parameters $b$=0--0.15$b_{m}$, and 
mid-central collisions, with impact parameters $b$=0.15--0.35$b_{m}$, 
where the maximum impact parameter  is $b_{m} \approx$12~fm. To 
include the stochastic clusterization we use the coordinates and 
momenta of all nucleons at 40 fm/c after the collisions start. We have 
verified that the final results  do only weakly depend on the 
simulation time within reasonable variation. The reason is that 
the following CB and SMM procedures 
take effectively into account the possible variations of the particle 
numbers, their positions and velocities in the local 
clusters. An essential improvement introduced for this study is the 
explicit treatment of the residue nuclei of target and projectile, which 
consist of bound and non-interacting nucleons of colliding nuclei. In 
this case for description of their decay with the fragment production 
we also use SMM. All new protons and neutrons produced after 
UrQMD, including ones escaped from the residues after a simple 
scattering, 
are treated with CB and SMM model, as was done previously in 
Refs.~\cite{Bot21,Buy25,Tom25}. In the following analysis we denote 
these free protons after UrQMD as the initial protons.

In Fig.~1 we show typical rapidity ($Y$) distributions of the initial 
protons after UrQMD calculations with the impact parameters adopted 
for central and mid-central collisions. The plots are given in the center 
of mass system (the corresponding center of mass rapidity is 
$Y_{cm} \approx$0.38). 
We observe very broad distributions of these 
protons for all UrQMD set-ups, and both for central and mid-central 
collisions. However, in mid-central collisions many nucleon are 
concentrated in the target- and projectile-residues. In particular, in the 
CAS case, nearly a half of the protons are kept in the residues  around 
the target and projectile rapidities due to the frozen-Fermi-approximation 
\cite{Ble99}. In the CMF case many 
nucleons can leave the residues after gentle potential interaction, 
however, they still have momenta close to the residue momentum and 
accompany the residues. 
\begin{figure} [tbh]
\begin{center}
\includegraphics[width=9 cm]{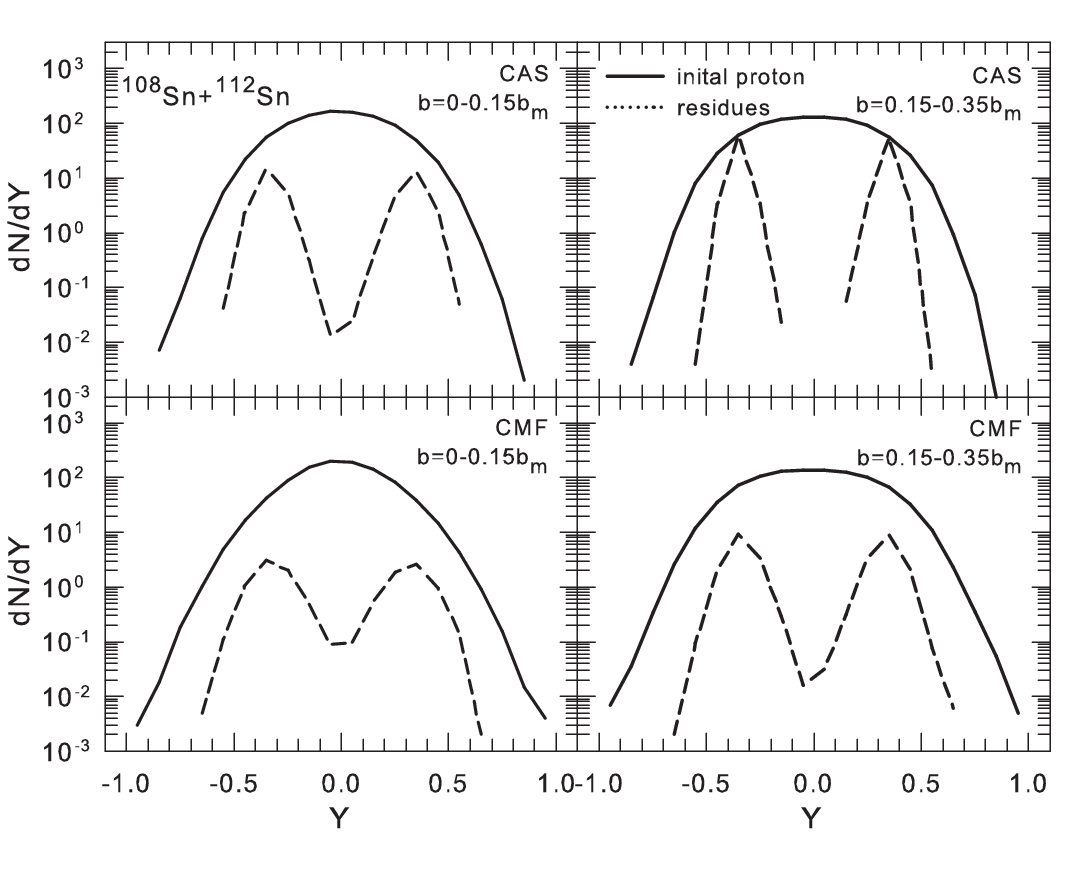}
\end{center}
\caption{\small{Rapidity distributions (dN/dY) of initial protons after 
the UrQMD CAS (top panels) and UrQMD CMF (bottom panels) 
calculations for central (left panels) and mid-central (right panels) 
collisions of $^{108}$Sn and $^{112}$Sn at 270 MeV/nucleon beam 
energy. The rapidity distributions of the protons accumulated in the 
target and projectile residues at central and mid-central collisions 
are shown with dashed lines. 
Relative impact parameters are noted in the figure.}}
\label{fig1}
\end{figure} 

In the following we subdivide the rapidity axis in three regions, in which 
the formation of nuclei may be dominated by different processes: The 
backward target-like region (with the rapidity $Y$ from -0.56 to -0.10), the 
midrapidity region ($Y$ from -0.10 to 0.10), and the forward projectile-like 
region ($Y$ from 0.10 to 0.56). The statistical decay of the target and 
projectile residues contributes strongly to the fragment 
production in their kinematic regions. While at the mid-rapidity the 
secondary formation of nuclei via interaction of initial nucleons 
dominates. In the following these rapidity regions will be abbreviated as 
BKW, MID and FRW correspondently.

In each collision the beam direction is always the z--axis. The impact 
parameter is along the x--axis, therefore, the reaction plane is determined 
by z--x axes. The y--axis is perpendicular to the reaction plane. 
Correspondently, the momenta of particles (in the center of mass system) 
respective to these axes we define as $P_{x}$ and $P_{y}$. Therefore, 
the transverse momentum in the plane perpendicular to the beam axis 
is $P_{t}=\sqrt (P_{x}^2+P_{y}^2)$. Transverse momenta of particles are 
often used for the comparison with experimental data. In Fig.~2 we 
show the transverse momentum distributions for initial protons after 
calculating UrQMD CAS and CMF, with central and mid-central impact 
parameters, as a complementary figure to Fig.~1. We compare the 
corresponding distributions for the BKW, MID, and FRW rapidity regions. 
One can see that their forms look similar at different rapidities. However, 
for mid-central collisions the MID yield of low-energy protons is slightly 
lower than the BKW and FRW yields. Because the MID protons have a 
larger probability for their subsequent interactions with the two located 
nearby residues, and this can lead to their additional acceleration. 
\begin{figure} [tbh]
\begin{center}
\includegraphics[width=9 cm]{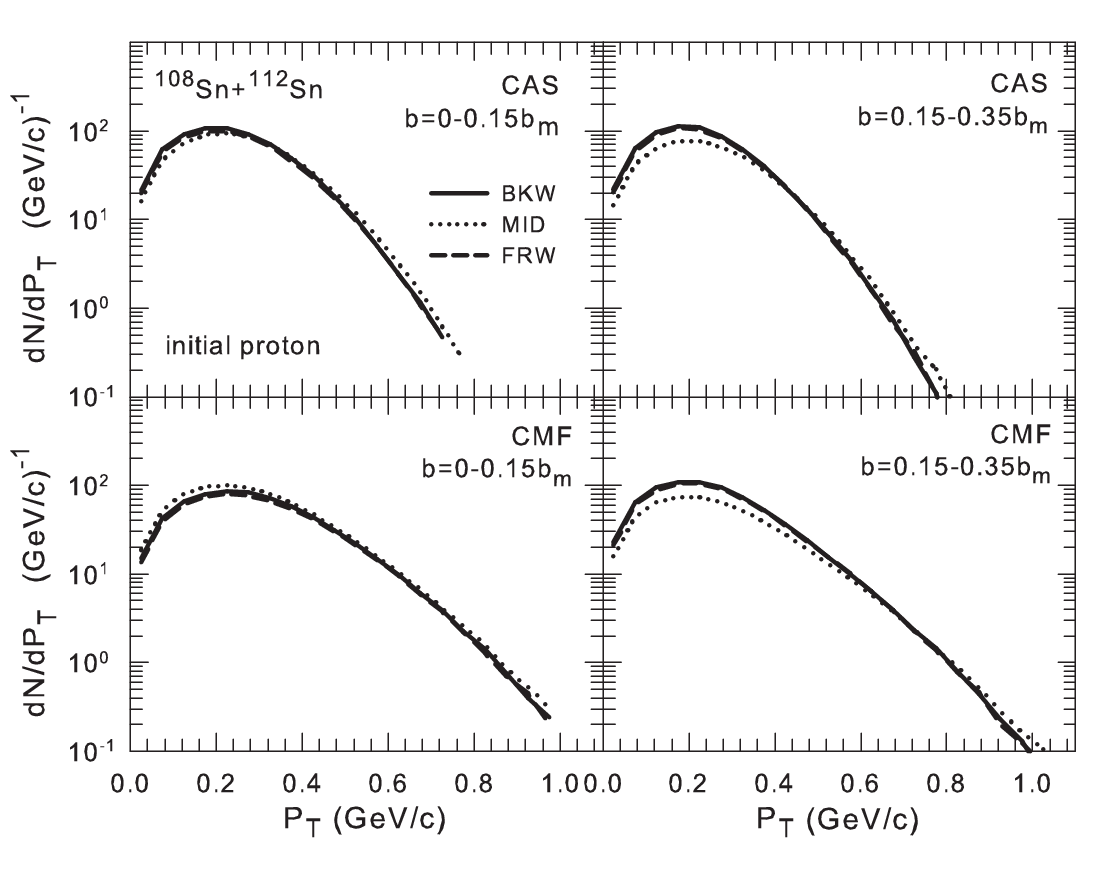}
\end{center}
\caption{\small{Transverse momentum distributions (dN/dP$_t$) of 
initial protons after the UrQMD CAS (top panels) and CMF (bottom 
panels) calculations for central (left panels) and mid-central (right 
panels) collisions of $^{108}$Sn and $^{112}$Sn at 270 MeV/nucleon 
beam energy. The parameters are as in Fig.~1. In each panel we show 
the distributions in BKW, MID, and FRW rapidity regions.}}
\label{fig2}
\end{figure} 

To understand the reason of asymmetries in mid-central collisions it is 
instructive to investigate the initially free (i.e., not bound in the residues) 
proton distributions along x-- and y--axes.  We propose to consider 
separate momentum distributions in the reaction plane and perpendicular 
to the reaction plane. In the top panels of Fig.~3 we show the momentum 
distributions of the initial protons after UrQMD (CAS and CMF) calculations 
along the x--axis for the selected different rapidity regions: in the 
backward direction (BKW), at middle rapidity (MID), and forward 
rapidity (FRW). We see that there is an essential shift in the $P_{x}$ 
distributions between the forward and backward emission. There is a 
similar shift of the momenta of the whole target and projectile residues, 
that was under study since long ago (e.g., see Ref.~\cite{Mag00}). 
It is related to the transition from the collective interaction (attraction) of 
nuclei at low energy to the interaction between individual nucleons of 
colliding nuclei at high energy. Therefore, such a "repulsive" shift can 
be a consequence of the momentum conservation after the interactions 
of nucleons of the target and projectile. As we also see in Fig.~3, this 
shift can be increased by including the potential interaction of nucleons. 
Since it is easy to interact secondary with nucleons which are not bound 
in the residues but accompany them nearby in the phase space. 
The $P_{y}$ distributions (perpendicular to the 
reaction plane) are similar at all rapidities. On the other hand, when we 
compare $P_{x}$ and $P_{y}$ we see that the $P_{y}$ distribution is 
slightly broader than the $P_{x}$ distribution in the midrapidity region. 
This is a very important 
effect, and it is related to the screening of protons with large momenta 
(produced in the earliest collisions of nucleons from target and projectile) 
in $x$-direction by the target and projectile residues. 
\begin{figure} [tbh]
\begin{center}
\includegraphics[width=9 cm]{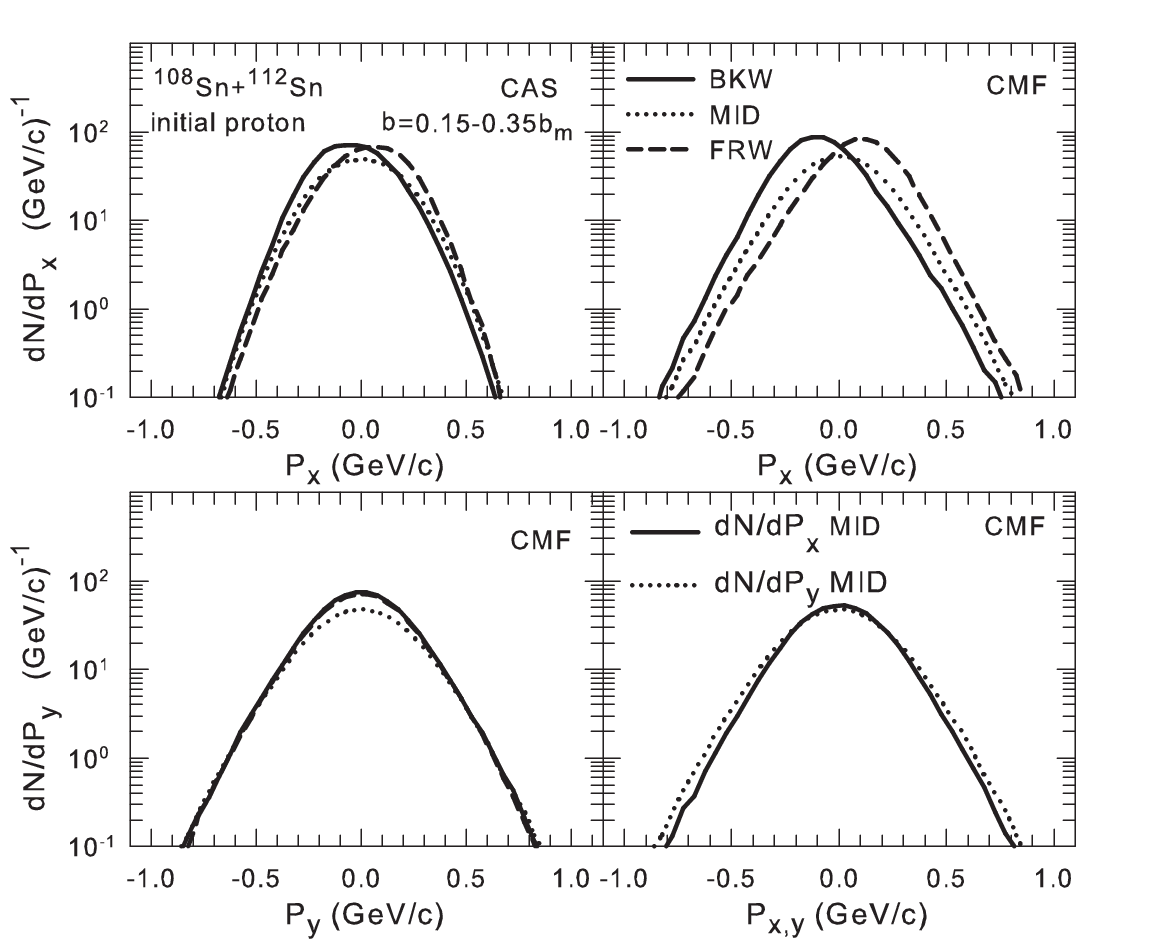}
\end{center}
\caption{\small{The reaction as in Figs.~1, 2. Top panels: the momentum 
distributions $P_{x}$ of the initial protons along the nuclei collision line 
in the reaction plane, for the CAS (left) and CMF (right) versions, in 
mid-central collisions, for BKW, MID, and FRW rapidities. The bottom-left 
panel: the momentum distributions $P_{y}$ of the protons perpendicular 
to the reaction plane, for the considered rapidities, CMF version. The 
bottom-right panel:  comparison of $P_{x}$ and $P_{y}$ distributions at the 
MID rapidity, CMF version.}} 
\label{fig3}
\end{figure} 

This anisotropy may be more prominently seen if we introduce the 
concepts of the direct ($V_1$) and the elliptic ($V_2$) flows by averaging 
overall protons in the certain rapidity ranges: 
$V_1 = \langle P_{x}/P_{t} \rangle$, and 
$V_2 = \langle (P_{x}^{2}-P_{y}^2)/P_{t}^2 \rangle$. 
These flows were previously analyzed in the literature (see, e.g., 
Refs.~\cite{Rei12,LeF16,Bot17a,Tar24,Gao23,Tom25} and references in), 
however, without involving the explicit analysis of $P_{x}$ and $P_{y}$ 
distributions. In Fig.~4 we show the direct and elliptic flow components 
for the initial protons only,  without protons accumulated in the target 
and projectile spectator residues. 
\begin{figure} [tbh]
\begin{center}
\includegraphics[width=9 cm]{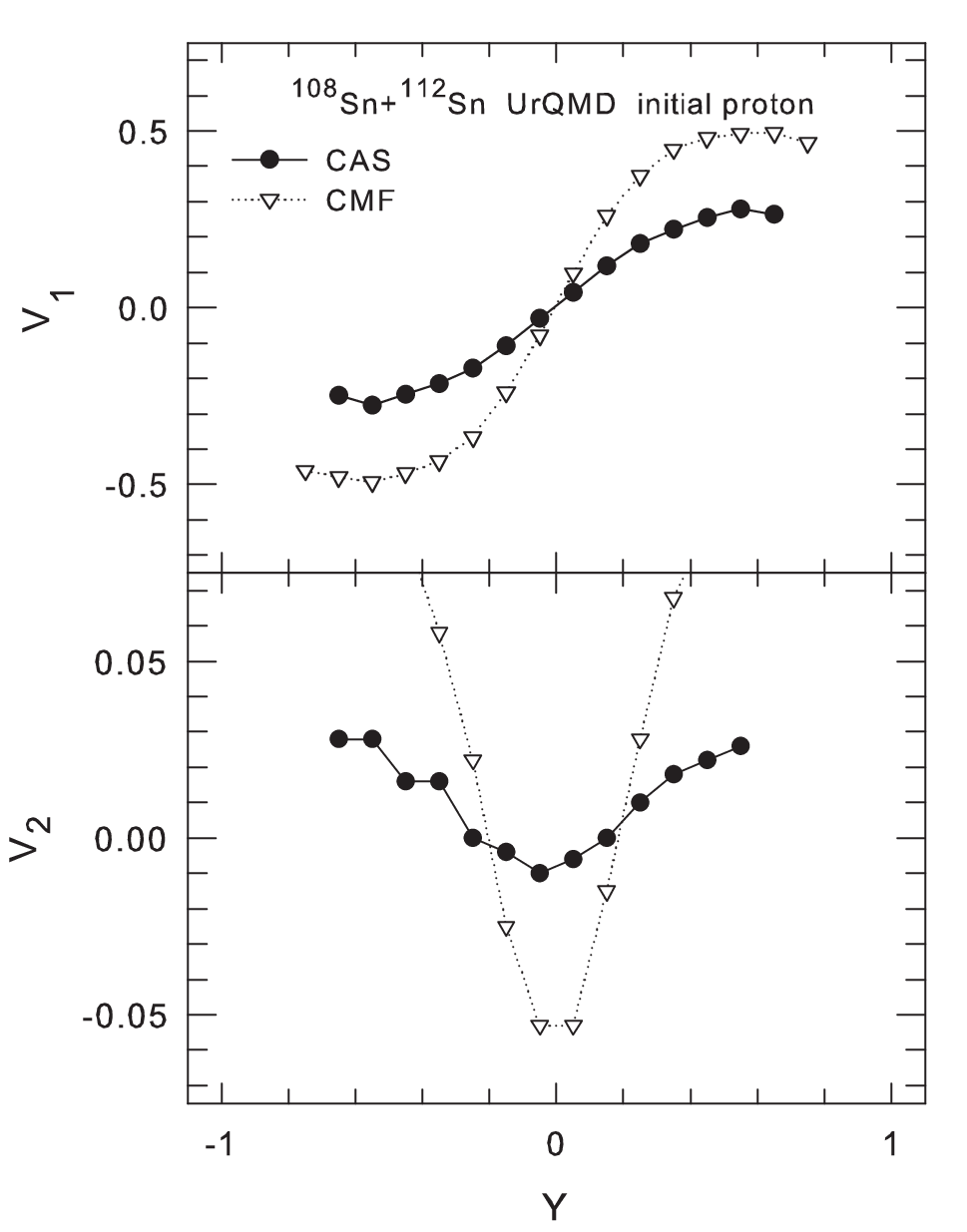}
\end{center}
\caption{\small{For mid-central collisions of $^{108}$Sn and $^{112}$Sn 
at 270 MeV/nucleon. Top panel: the direct flow 
$V_1$ distribution of initial protons versus rapidity $Y$ after calculating 
UrQMD (CAS and CMF set-ups). Bottom panel: the corresponding 
elliptic flow $V_2$ distributions.}} 
\label{fig4}
\end{figure} 

The behavior of $V_1$ and $V_2$ versus rapidity is a direct consequence of 
the $P_{x}$ and $P_{y}$ distributions which were shown in Fig.~3. As was 
previously generally established in peripheral and mid-central collisions at 
the beam energies higher than the Fermi energy the target and projectile 
residues do not attract but deviate in opposite directions from each other 
after the interaction of the participant nucleons \cite{Mag00}. It looks like 
they are repelled at intermediate energies. This can be explained as a 
consequence of the momentum conservation, which takes place even in 
elementary nucleon rescatterings. This process should lead to an increase 
of $V_1$ with rapidity, and we observe it in the both CAS and CMF cases. 
The potential interaction of nucleons introduced in the CMF simulations 
enlarges this effect. As we have mentioned, in the midrapidity region the 
screening of the produced particles by the residues in $x$-direction takes 
place. This should lead to the local minimum of $V_2$ around $Y$=0, 
since $P_{y}$ has a broader distribution than that of $P_{x}$. The CMF potential  
enlarges this effect also. 
This can be explained by increasing the number of nucleons which 
accompany the residues in the CMF case. Since such nucleons are not 
Pauli-blocked their secondary interaction with primary particles is more 
probable than for the residue nucleons. 
We expect that other additional interactions between nucleons, which 
make the $P_{y}$ nucleon distributions wider, may lead to a even more 
pronounced minimum of $V_2$ around $Y$=0.

\section{Clusterization and statistical production of final nuclei}

After the UrQMD calculations we analyze the coordinates and momenta of 
all particles (in each collision) and select the nucleons which are close in 
the phase space. Because of the remaining nuclear interaction these nucleons 
form nuclear clusters, which are generally excited and decay 
afterwards with producing the final nuclei and nucleons. Usually, in transport 
models this process is not considered in detail because these phenomena and 
forces which are important at very low nucleon energies are not important for 
high energy interactions where transport models (like UrQMD) are usually 
applied. The hybrid approaches, like the one presented here, which can 
involve the coalescence or statistical models, are more effective in this case.

For the determination of the primary clusters we use the Clusterization of 
Baryons (CB) model, which is described in detail in 
Refs.~\cite{Bot21,Bot15,Neu00}, and based on the phase space analysis. 
In this approach we effectively divide the expanded nuclear matter into 
excited clusters, and consider the evolution of such clusters afterwards with 
the statistical SMM model on an event-by-event basis. 
By considering all baryons 
after the UrQMD stage we assume that some baryons can produce a cluster 
with mass number $A$ if their velocities relative to the center-of-mass 
velocity of the cluster is less than a velocity parameter $v_c$. Accordingly 
we require $|\vec{v}_{i}-\vec{v}_{cm}|<v_{c}$ for all $i=1,...,A$, where 
$\vec{v}_{cm}=\frac{1}{E_A}\sum_{i=1}^{A}\vec{p}_{i}$ ($\vec{p}_{i}$ 
are momenta and $E_A$ is the total energy of all baryons in the primary 
cluster). In addition, we have included the analysis of the space coordinates 
of nucleons. As we have learned from analyses of multifragmentation data 
\cite{SMM,Bot06,FASA}, the density of nuclear matter in the phase 
coexistence region around 0.1--0.3$\rho_0$ (using the 
normal nuclear density $\rho_0 \approx 0.15$ fm$^{-3}$). Therefore, we 
have put an additional restriction on the primary clusterization by assuming 
that only nucleons with distances less than 2$A^{1/3}$~fm from the center of 
mass of 
the cluster can be considered as part of this cluster. From a general estimate 
the $v_c$ parameter should be around the Fermi velocity at normal nuclear 
density ($\approx$~0.1--0.25$c$). In the following, as a realistic value, 
which is consistent with our previous analyses \cite{Bot21,Bot22}, we have 
selected $v_c$=0.21$c$. However, the final decision on the cluster 
parameter should be done after the evaluation of the cluster excitation 
energies/temperatures, which characterize the coexistence region, since this 
parameter is mostly responsible for the formation of the clusters.We 
know from previous experimental multifragmentation studies that the 
excitation energies of the sources in this region can reach about 5--10 MeV 
per nucleon \cite{Dag99,Xi97,Ogu11,EOS,MSU,INDRA,TAMU,Vio01,Pie02}.  
Based on the dynamical calculations and analysis by the ALADIN experiment 
and other data \cite{Xi97,Bot95,EOS,Dag99,Bot17}, we deduce the average 
excitation energy of clusters to be around 8 MeV per nucleon, for the clusters 
which are essentially smaller than the sizes of the projectile and target.

As was established in theory and from the analysis of experiments 
\cite{FOPI10,Bot22} 
mainly small clusters are formed from the nucleons involved in active 
interactions during the dynamical stage in central collisions. In mid-central 
collisions a considerable amount of nuclear matter is accumulated in target 
and projectile nuclear residues, consisting of weakly interacting and 
non-interacting nucleons. This large fraction of nucleons may not be involved 
in both the primary nucleon-nucleon interactions and in the secondary 
hadron interactions (with new produced particles). It is important to 
calculate the evolution of the residual nuclei after UrQMD. Their proton 
fractions are also shown in Fig.~1 with dashed lines around the rapidities of 
the colliding nuclei. Their decay leads to a typical projectile/target 
multifragmentation picture which was previously explored in detail 
\cite{SMM,Bot95,Xi97,Ogu11,EOS}.

We apply our clusterization procedure, and in Fig.~5 we show the total 
mass number distributions of all primary excited clusters. We suggest 
that the states of such clusters correspond to the coexistence region of the 
nuclear phase transition, and their matter is in local chemical equilibrium. 
The distributions include both, the small CB clusters formed from the 
participants in the mid-rapidity region, as well as big residual nuclei. We 
should emphasize the different nature of these two groups of clusters: 
The relatively small clusters are coming from the stochastic clusterization 
in the rapidly expanding and dilute nuclear matter in midrapidity zone. 
While the residues can be just very excited after the collision and may 
expand to the low-density region under the thermal pressure. One can see 
from Fig.~5 that in mid-central collisions the residues play a very important 
role, since they mainly provide large excited clusters. 
These (slightly repulsive from each other) residues and the 
accompanied nucleons move in the direction of the target and projectile, 
and thus form the non-isotropic flow of matter. Namely the secondary 
interaction of the primary produced particles with this matter is responsible 
for the observed asymmetries. 
\begin{figure} [tbh]
\begin{center}
\includegraphics[width=9 cm]{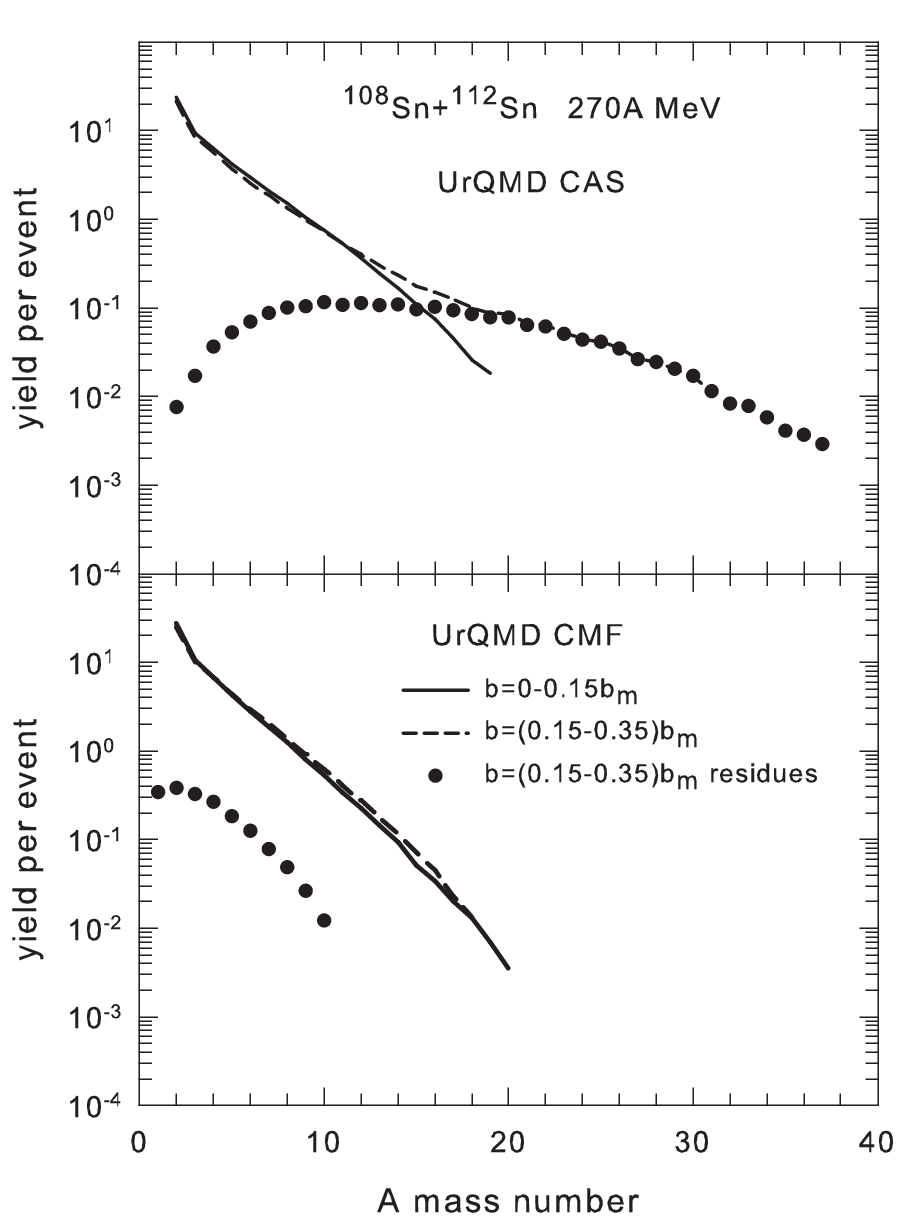}
\end{center}
\caption{\small{Mass distributions of the primary nuclear clusters including 
the fractions of the target and projectile spectator residues obtained after 
UrQMD calculations of mid-central collisions of $^{108}$Sn and $^{112}$Sn 
at 270 MeV/nucleon. Top and bottom panels present the CAS and CMF case, 
correspondently.}} 
\label{fig5}
\end{figure} 

In the later statistical stage of the reaction we describe the decay of all 
excited clusters and residues with the SMM model. For this purpose we 
assume the local chemical equilibrium in such clusters and use the well 
developed theory of the multifragment decay \cite{SMM}. In our CB and 
SMM calculations we have adopted the standard parameters which were 
used previously for description of experimental data \cite{SMM,Ogu11}. 
The excitation energy of both the small clusters and residues are 
consistent with what was found in analyses of many experiments 
\cite{Bot95,Xi97,EOS,MSU,INDRA,TAMU,Dag99}. This fast 
multifragmentation process (typical multifragmentation time 
$\sim 100 fm/c$ \cite{Vio01,Pie02} is established in these 
reactions) and SMM describe it very well.

In the following figures we show the results obtained after the 
de-excitation, which leads to the production of final nuclei and nucleons, 
i.e., the nucleation process. We label all these calculations as 
UrQMD+CB+SMM. The general examples of the influence of this 
nucleation stage on the final yields and energy of produced nuclei one 
can find in Refs.~\cite{Bot22,Buy25}. As instructive examples in the 
following theoretical analysis we show
the production of protons and $^{4}$He nuclei, since they 
present different reaction processes: The protons are the particles produced 
both in the primary (dynamical) stage and in the secondary (statistical) 
stage. While $^{4}$He are produced in the secondary stage both from 
participant nucleons and from the decays of residues. Therefore, they can 
be effectively used for searching the physical reason of the particle 
asymmetries.

In Figs.~6 and 7 we show the final yields and transverse momenta of protons 
and $^4$He. It is important that the nucleation process, in addition to the 
production of new nuclei, can change the proton production and their 
momenta. This can be seen in comparison with their initial yields and 
momenta which were shown above in Figs.~1 and 2. One can see that the 
yields of protons decrease strongly, since a considerable fraction of protons 
is accumulated in light nuclei. However, the shape of the distribution 
remains similar, and that may support the results of previous analyses 
\cite{Rei12,LeF16,Tar24} which are based on 
determining the particle asymmetries after the dynamical stage only. 
In Fig.~7 we demonstrate the results for the mid-central collisions, since 
it is more relevant for the analysis of asymmetries due to the existence 
of large residues. Moreover, mid-central collisions are usually 
analysed in the corresponding experiments. 
\begin{figure} [tbh]
\begin{center}
\includegraphics[width=9 cm]{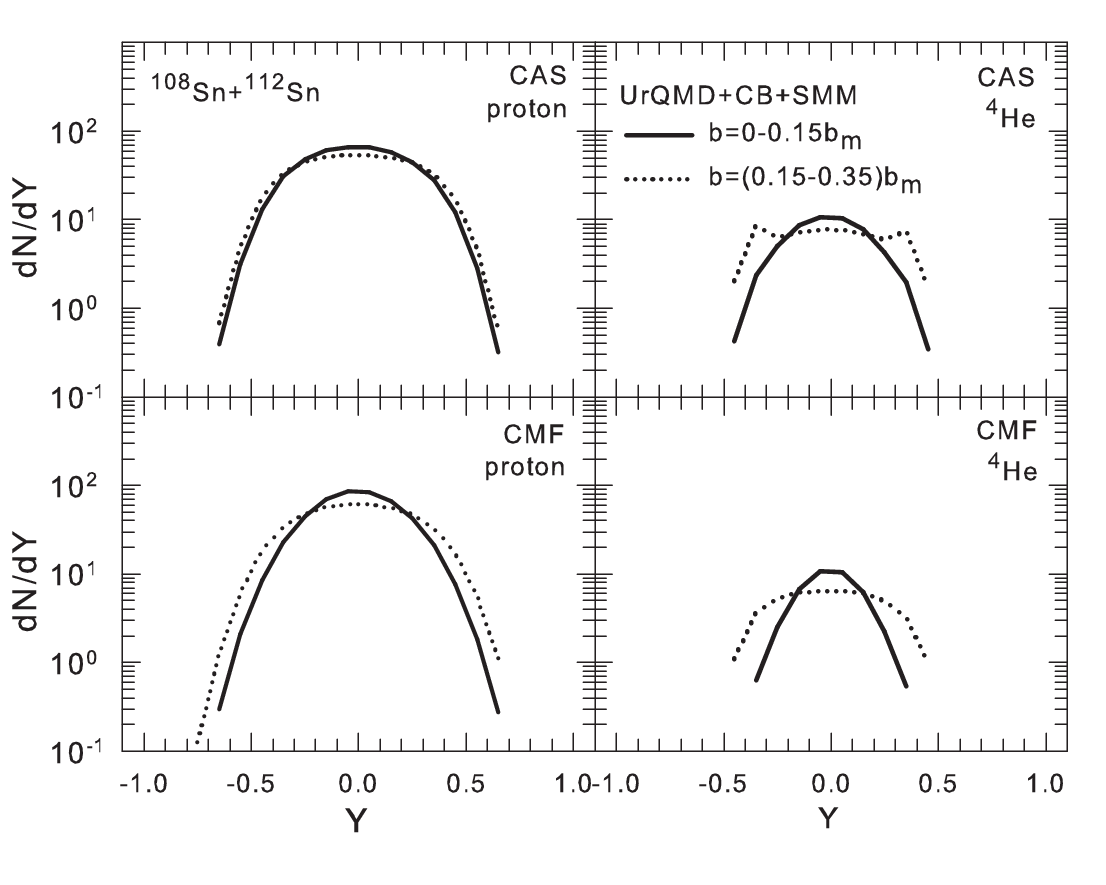}
\end{center}
\caption{\small{Rapidity distributions of protons (left panels) and $^4$He 
(right panels) after UrQMD+CB+SMM calculations. The CAS version is in 
top panels and the CMF version is in bottom panels, for central and 
mid-central collisions of $^{108}$Sn and $^{112}$Sn at 270 MeV/nucleon 
beam energy. Impact parameters are noted in the figure.}} 
\label{fig6}
\end{figure} 

\begin{figure} [tbh]
\begin{center}
\includegraphics[width=9 cm]{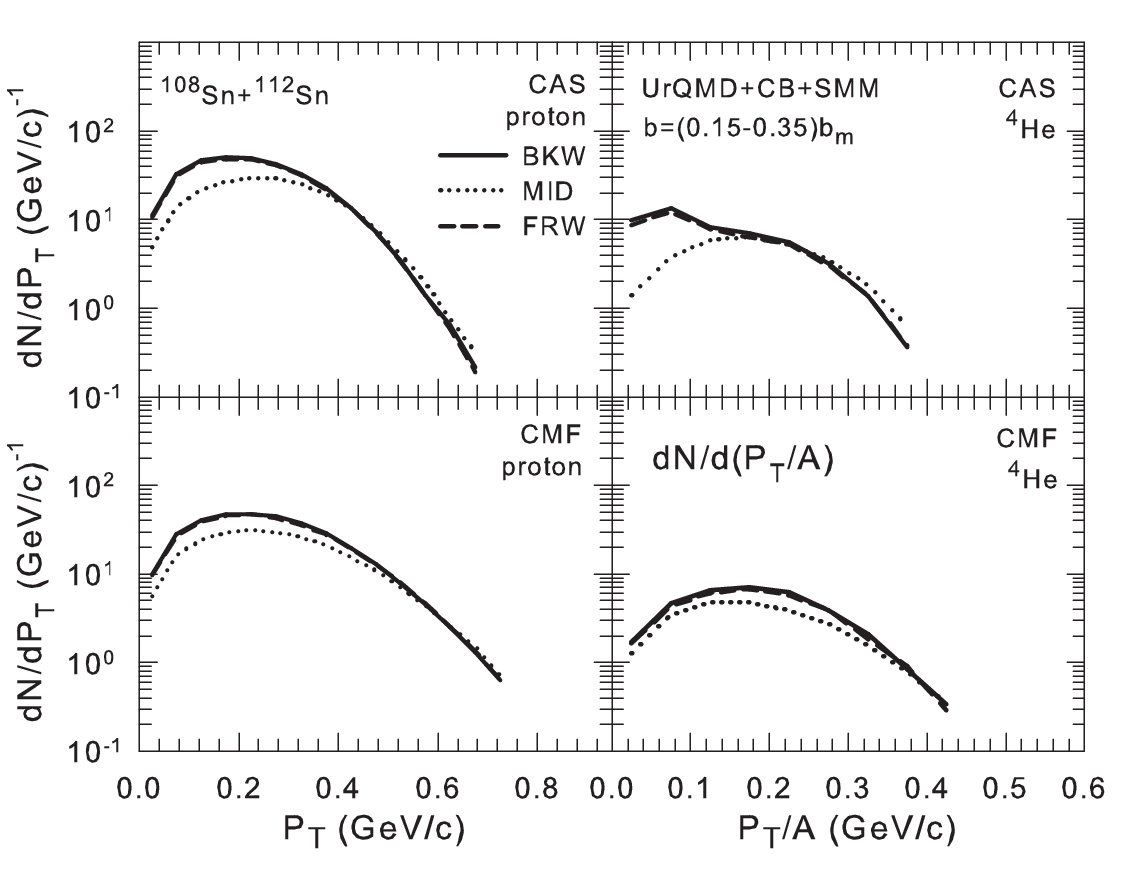}
\end{center}
\caption{\small{Transverse momentum distributions of protons and $^4$He 
(momentum per nucleon) after UrQMD+CB+SMM calculations. The reaction 
and notations are as in Fig.~6. In each panel we show the distributions in BKW, 
MID, and FRW rapidity regions.}}
\label{fig7}
\end{figure} 

It is also seen from Figs.~6 and 7 that the UrQMD CAS and CMF 
versions lead to qualitatively similar results. Still a quantitative difference 
remains which may be important for a detailed comparison with 
experimental data and the extraction of the nucleon-nucleon interaction in 
matter. The mid-central collisions are characterized by broader rapidity 
distributions than in central collisions. The protons with low transverse 
momenta at mid-rapidity 
are relatively suppressed, since they are in more dense environment and 
are intensively involved in the nucleation. The transverse momenta (per 
nucleon) of the produced $^{4}$He are naturally lower than for protons, 
since the low energy particles tend to form clusters with larger probability. 
The local maxima of $^{4}$He at low transverse momentum and around  
the residue rapidities for the CAS case are related to the standard 
multifragmentation of rather big residues.

In Figs.~8, and 9 we show the results of the CMF version only, since 
the CAS version leads to a qualitatively similar physical picture. The 
final proton $P_{x}$ and $P_{y}$ distributions shown in Fig.~8 for 
different rapidity ranges 
should be compared with the Fig.~3 results for protons to understand 
the influence of the nucleation: We see the same shifts of the FRW and 
BKW distributions of $P_{x}$ and a broader MID distribution of $P_{y}$ 
in comparison with $P_{x}$. 
Therefore, we expect qualitatively the same asymmetries. Light nuclei 
(e.g., $^{4}$He in the right panels of Fig.~8) show a similar behavior. 
They have lower momenta per nucleon as a result of the predominant 
clusterization of nucleons with low energy. A detailed analysis of the 
momentum contributions to the direct and elliptic flows in the FWD, 
MID and BKW rapidity ranges is presented in Fig.~9. In the top panels 
we provide the particle yields, for convenience. One observes that the 
values of $V_1$ depends on the momenta differently at different 
rapidities: $V_1$ is positive for FRW and negative for BKW, because 
of the corresponding shifts of the $P_{x}$ distributions. Obviously, 
$V_1$ is larger for $^{4}$He than for protons since more nucleons with 
the corresponding momenta are involved in their formation. 
The $V_2$ values becomes positive for FRW and BKW since $P_{x}$ 
is larger (in absolute values) than $P_{y}$ , because of the 
$x$-distributions shift to negative (BKW) and positive (FRW) 
sides. But in the MID rapidity region  the absolute values of $P_{y}$ is 
slightly larger, because its distribution has a larger width. This leads to 
decreasing $V_2$ at the midrapidity. The effect is especially prominent at 
high transverse momenta because the high energy nucleons are 
produced at the earliest nucleon collisions, at the reaction stage when the 
residues are still close to the collision point. Therefore, the probability 
for such particles to interact secondary and to be captured by the residues 
along the $x$-axis is higher.  
\begin{figure} [tbh]
\begin{center}
\includegraphics[width=9 cm]{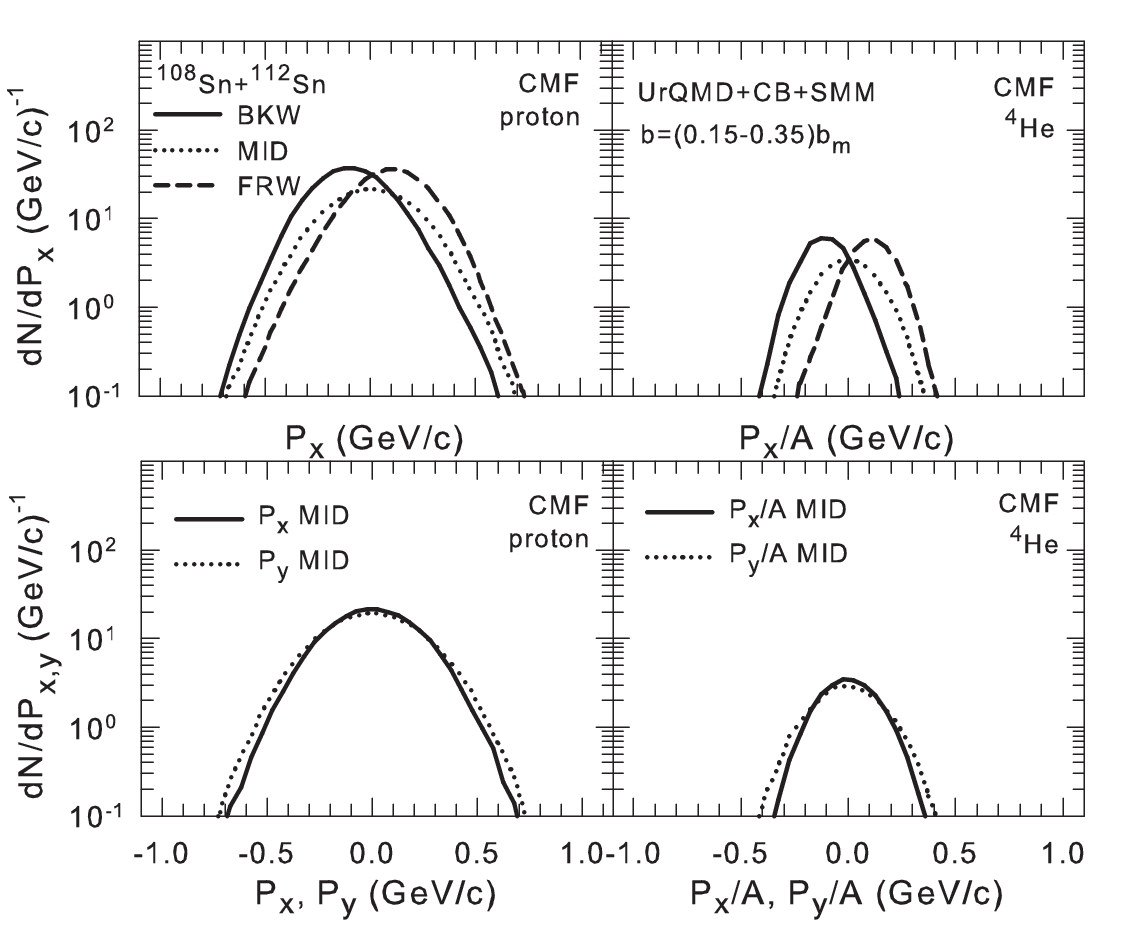}
\end{center}
\caption{\small{The momentum distributions $P_{x}$ of the final protons  
(top-left panel) and  $^4$He (top-right panel), momentum per nucleon, after 
UrQMD(CMF)+CB+SMM,  in mid-central collisions, for BKW, MID, and FRW 
rapidities. Bottom panels:  comparison of $P_{x}$ and $P_{y}$ distributions at 
the MID rapidity, for the protons (left) and $^4$He (right). Same reaction as 
in Fig.~7.}} 
\label{fig8}
\end{figure} 

\begin{figure} [tbh]
\begin{center}
\includegraphics[width=9 cm]{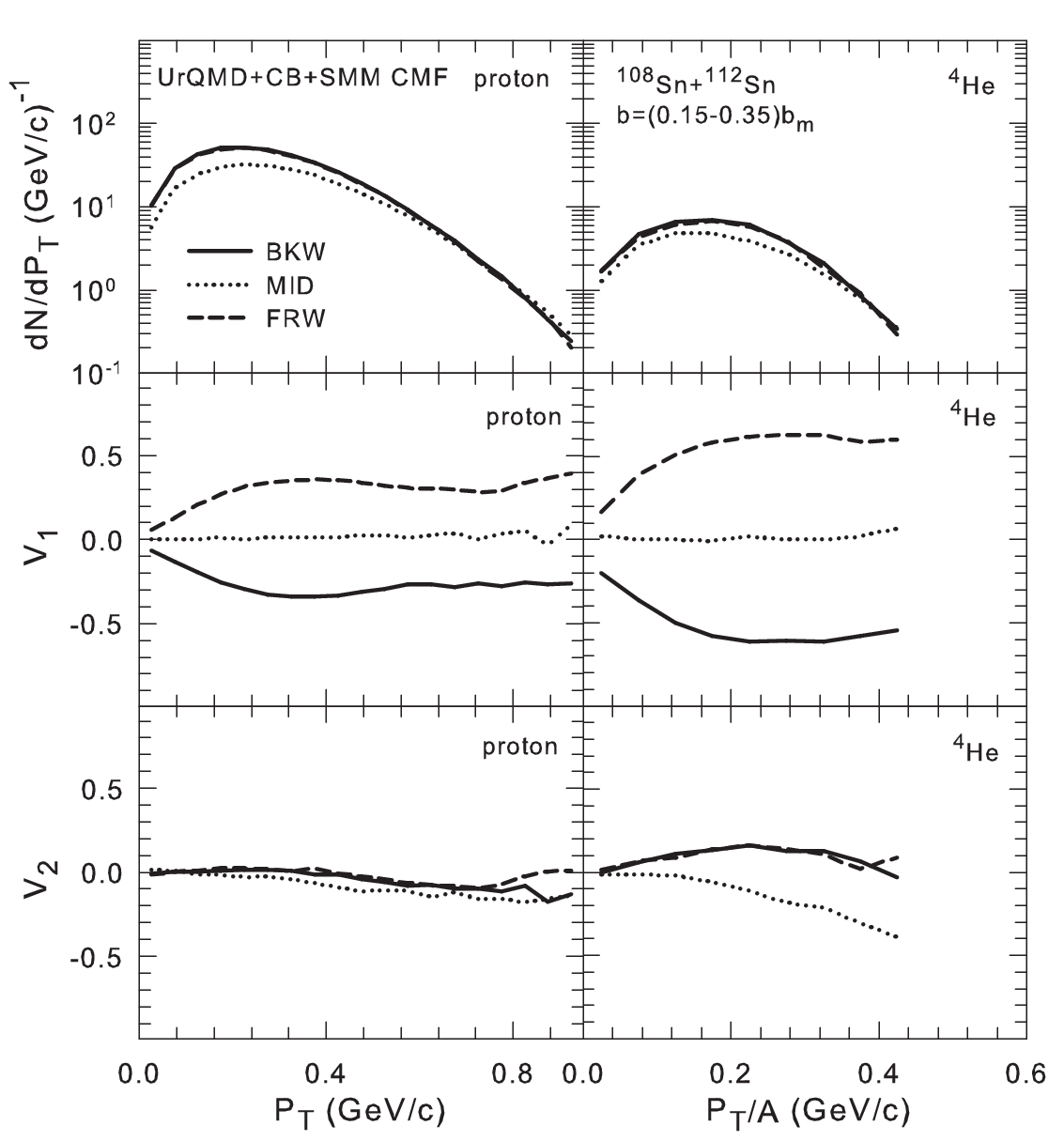}
\end{center}
\caption{\small{Calculations UrQMD(CMF)+CB+SMM for mid-central 
collisions of $^{108}$Sn and $^{112}$Sn at 270 MeV/nucleon, for BKW, 
MID, and FRW rapidities. Characteristics of final protons are on left panels, 
for $^4$He - right panels, versus transverse momenta per nucleon. 
Top panels: the yields of protons and $^4$He. Middle panels: the direct 
flow $V_1$ distributions, and  bottom panels: the elliptic flow $V_2$ 
distributions.}} 
\label{fig9}
\end{figure} 

\section{Analysis of experimental data}

We present in Figs.~10 and 11 the analysis of the experimental data 
obtained in Ref.~\cite{Kur25}.  As for the experimental data it is plotted 
versus the reduced rapidity $Y_{0} = Y/Y_{cm} - 1$. We show 
all light charged particles from protons to $^4$He. Similar to the 
AMD model calculations in Ref.~\cite{Kur25} we are 
only able to reproduce qualitatively the observed trends for $V_1$ and 
$V_2$. 
Our calculations show the following tendencies, which are solidly 
established within our approach in the previous sections: $V_1$ 
evolves from negative to positive values with rapidity with increasing 
slope for larger particles. The observed values are larger for the 
UrQMD--CMF setup than for CAS set-up. The $V_2$ values have 
a minimum around $Y_0$=0 and rapidly increase toward the sides of 
target and projectile rapidities. 
 
\begin{figure} [tbh]
\begin{center}
\includegraphics[width=9 cm]{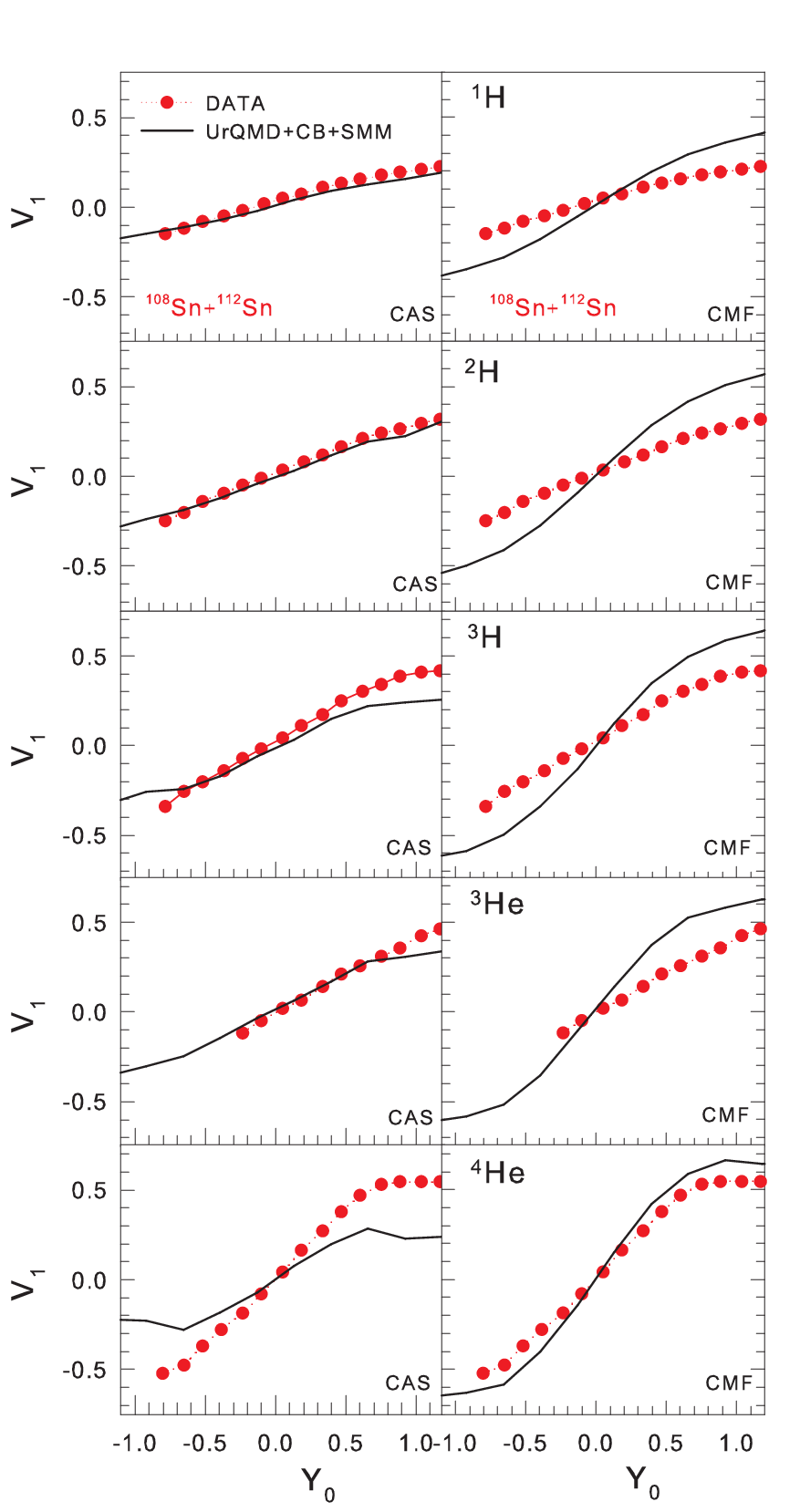}
\end{center}
\caption{\small{The comparison of experimental data \cite{Kur25} on 
the direct $V_1$ flows versus the reduced rapidity for $^1$H, $^2$H, 
$^3$H, $^3$He, and $^4$He particles, see panels from top to bottom, 
obtained in mid-central collisions of $^{108}$Sn and $^{112}$Sn at 
270 MeV/nucleon beam energy with our UrQMD+CB+SMM calculations,  
by using UrQMD CAS (left panels) and CMF (right panels) versions.}} 
\label{fig10}
\end{figure} 
 
\begin{figure} [tbh]
\begin{center}
\includegraphics[width=9 cm]{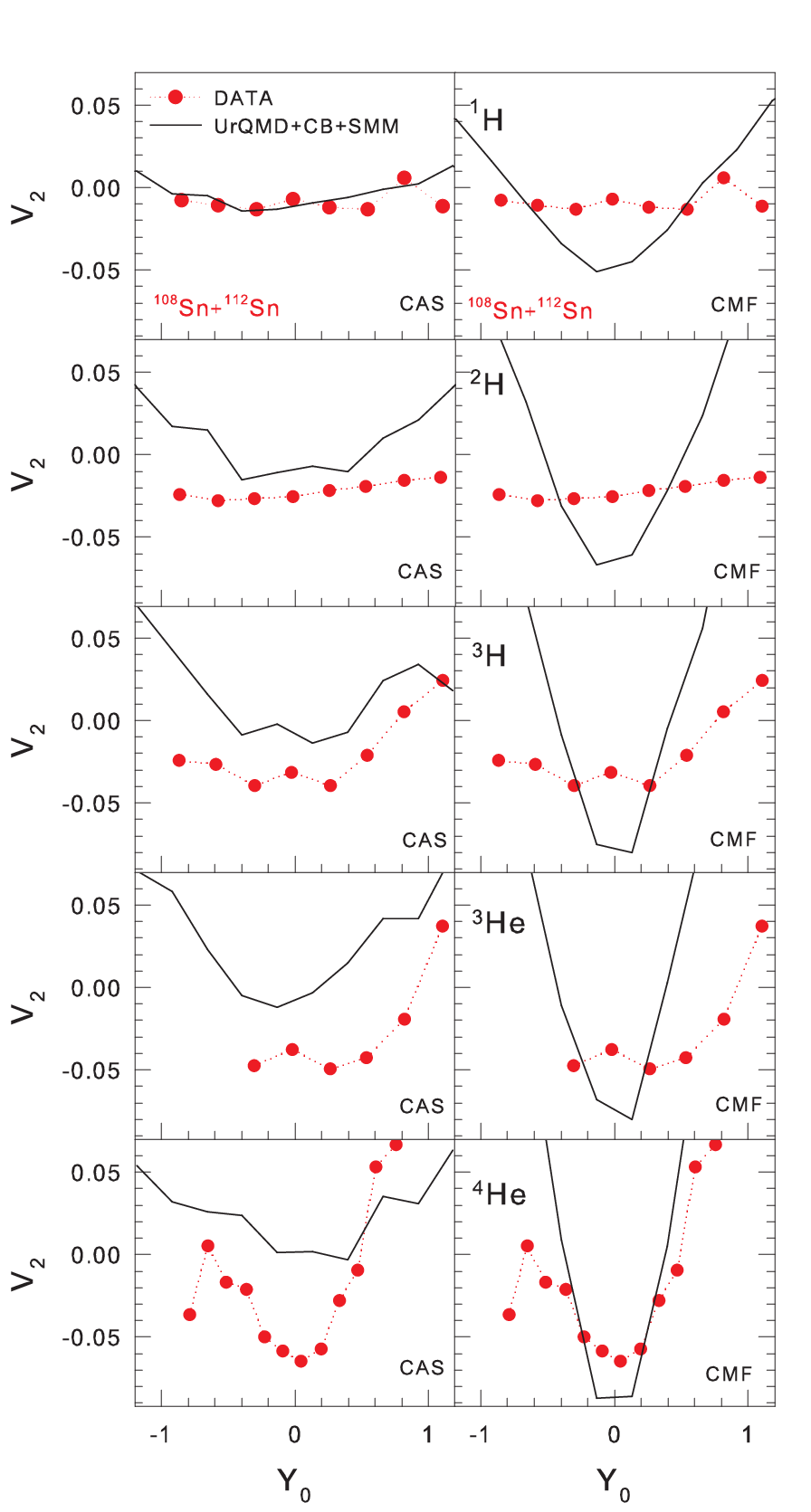}
\end{center}
\caption{\small{The comparison of experimental data \cite{Kur25} on the 
elliptic $V_2$ flows the versus reduced rapidity for $^1$H, $^2$H, $^3$H, 
$^3$He, and $^4$He particles, see panels from top to bottom, obtained in 
mid-central collisions of $^{108}$Sn and $^{112}$Sn at 270 MeV/nucleon 
beam energy with our UrQMD+CB+SMM calculations,  by using UrQMD 
CAS (left panels) and CMF (right panels) versions.}} 
\label{fig11}
\end{figure} 

The comparison of our theoretical results with the experiment should be 
considered as a qualitative estimate only, since the exact experimental 
filter is not available: As seen from Fig.~1 of the experimental paper 
\cite{Kur25} the detectors do not measure the particles with low transverse 
momenta effectively . While we predict very broad distributions, as 
shown in Figs.~2, 7 and 9 of our paper. As a consequence, in our analysis 
the protons are described better with the CAS version, but $^4He$ is 
better with the CMF version of UrQMD. At this analysis stage it is not 
possible to conclude definitely about what kind of the nucleon-nucleon 
potential is realistic at this beam energy. We can only claim that such 
a potential is important for the description of the production of large nuclei. 
Certainly new experiments and their analyses involving the experimental 
filters are necessary. Because 
the limitation in measuring momentum and angle distributions of produced 
particles may affect the final phase space population of the particles and 
lead to artificial asymmetry effects.

\section{Conclusions}

We have investigated the theoretical reasons for the appearance of the 
azimuthal asymmetries in the yields of light nuclei in low and intermediate 
energy 
nuclear collisions. Formally, it is related to the momentum distributions of 
the produced nuclei in the reaction plane and the perpendicular direction. 
It can be attributed to the projectile and target residues (together with the 
nucleons which accompany them) and their secondary interaction with 
previously produced particles. 
In particular, the direct flow $V_1$ asymmetry can be caused by the 
momentum conservation during the interaction of nucleons coming from 
the target and projectile along the line (x-axis) connecting the colliding 
nuclei. The momentum is partly transferred to the residues also. Another 
important effect, which is responsible for the elliptic flow $V_2$ asymmetry, 
is the screening of the produced high energy particles by both the residual 
nuclei consisting of spectator nucleons and by the accompanied nucleons 
which have velocities close to the residue ones. The behaviour of $V_1$ 
predicted 
for this case (e.g., in the center of mass system) is the increase 
from negative values at the target rapidity to positive values at the 
projectile rapidity. $V_2$ is usually positive around the target and 
projectile rapidity, however, it has a negative minimum at the midrapidity. 
The slope of the $V_1$  increase and the value of the $V_2$ minimum 
depend on nucleon-nucleon interactions and the size of the produced nuclei.

The asymmetry effects increase when we include the 
nucleon-nucleon potential interaction, since it leads to a broader 
momentum distribution of particles in the reaction plane. However, we 
believe that other in-medium processes influencing the nucleon-nucleon 
interaction should not be neglected. The Pauli blocking (see, e.g., 
discussion in Refs.~\cite{Ble99,urqmd1}) should be specially important 
when the interaction involves low energy spectator nucleons. 
The uncertainties caused by the nuclear interaction were discussed in the 
literature with the aim to extract the equation of state of nuclear matter 
from the experimentally measured asymmetries (see, e.g., 
\cite{LeF16,Tar24}). We believe that the azimuthal asymmetry is a very 
interesting phenomenon and it 
requires an additional analysis. As a next step a reliable experimental 
determination of the momentum distributions of nuclei along the collision 
axes ($x$ and $y$) on an event-by-event basis would be desirable. Starting 
from this knowledge one can proceed to the exclusive analysis of the 
correlation data with adequate transport and statistical models. 
In addition, special attention should be given to make the experimental 
filter of the analysis available.

\section*{Acknowledgements}

R.O. acknowledges a partial support of Institutional Share of 
Selcuk University provided from his TUBITAK (Scientific and 
Technological Research Council of T\"urkiye)--project 
numbered 123F344 for this work. R.O. and N.B. thanks for the 
hospitality of J.W. Goethe University Frankfurt am Main. 
N.B., A.S.B., and M.B. acknowledge DAAD (German Academic 
Exchange Service) and TUBITAK  support from a PPP exchange 
program under Project No. 124N105. T.R. gratefully acknowledges 
support from The Branco Weiss Fellowship - Society in Science, 
administered by the ETH Z\"urich. Computational 
resources were provided by the Center for Scientific Computing 
(CSC) of the Goethe University and the "Green Cube" at GSI, 
Darmstadt.

\end{document}